\documentclass[a4paper,UKenglish,cleveref,autoref,thm-restate]{lipics-v2021}
\nolinenumbers
\hideLIPIcs

\usepackage[toc,page,title]{appendix}
\usepackage{float}
\usepackage{xurl}
\usepackage{multicol}
\usepackage{physics}

\usepackage{tikz-cd}

\usepackage{newtxtext}
\usepackage{amsmath,amssymb,amsthm}
\usepackage{newtxmath}

\usepackage{graphicx}

\newcommand{\ZZ}{\mathbb{Z}}

\title{Linear Constraint Systems: Operator Satisfiability and Contextuality}

\author{Samson Abramsky}
{Department of Computer Science, University College London, WC1E 6EA London, UK}
{s.abramsky@ucl.ac.uk}
{https://orcid.org/0000-0003-3921-6637}
{EPSRC EP/V040944/1 Resources in Computation, UKRI 10050493 FoQaCiA}

\author{Jennivine Chen}
{Department of Physics and Astronomy, University College London, WC1E 6BT London, UK}{j.chen@liacs.leidenuniv.nl}
{https://orcid.org/0009-0006-5947-8692}
{}

\authorrunning{S. Abramsky and J. Chen} 

\Copyright{Samson Abramsky and Jennivine Chen} 

\ccsdesc[500]{Theory of computation~Design and analysis of algorithms}
\ccsdesc[500]{Theory of computation~Fixed parameter tractability} 

\keywords{Linear constraint systems, operator satisfiability, contextuality, quantum CSP, polynomial-time decidability} 

\acknowledgements{
JC thanks Amin Karamlou and Carmen Constantin for insightful discussions and comments during the development of this work.
}

\EventEditors{}
\EventNoEds{0}
\EventLongTitle{}
\EventShortTitle{}
\EventAcronym{}
\EventYear{}
\EventDate{}
\EventLocation{}
\EventLogo{}
\SeriesVolume{}
\ArticleNo{}

\begin{document}

\maketitle

\begin{abstract}
Operator satisfiability provides a non-commutative relaxation of classical constraint satisfaction and arises naturally in the study of non-local games. However, its complexity differs sharply from that of the classical problem, even for systems of linear equations. In this paper, we consider a constrained variant of operator \textsc{Lin-Sat}, denoted \textsc{Lin-Sat($\mu$)}, in which the operators are additionally required to satisfy the commutation relations specified by an alternating matrix $\mu$ over $\mathbb Z_d$. We show that for any $d$, \textsc{Lin-Sat($\mu$)} over $\mathbb Z_d$ is polynomial-time decidable, although the proof does not provide an efficient construction of a witnessing operator assignment. We then strengthen this result for prime $p$, and give an alternative algorithm for \textsc{Lin-Sat($\mu$)} over $\mathbb Z_p$ that is not only polynomial-time decidable, but also constructs a succinct description of a satisfying Pauli assignment, by labels and phases, in polynomial time whenever one exists. In the single-equation setting, we additionally show that this extends to arbitrary composite $d$. Finally, we connect \textsc{Lin-Sat($\mu$)} with commutation groups, and show that, over $\mathbb Z_d$, we can efficiently construct a contextual word  whenever the system admits an operator solution but no classical solution.
\end{abstract}

\section{Introduction}
Constraint satisfaction is a simple computational model which can express a wide range of problems in computer science~\cite{feder1998, kolaitis2003}. Boolean satisfiability, graph colouring, systems of equations, and problems from database theory can all be formulated as Constraint Satisfaction Problems (CSPs). Despite their common formulation, CSPs exhibit varying computational complexity. In the classical setting, the computational complexity of CSPs is very well understood, thanks to Schaefer's dichotomy theorem for Boolean CSP, and its subsequent generalisation to arbitrary finite domains by Bulatov and Zhuk~\cite{bulatov2017, schaefer1978, zhuk2020}. For a fixed finite Boolean constraint language, Schaefer's theorem gives polynomial-time decidability when the relations are instances of \textsc{2-Sat, Horn-Sat, Dual-Horn-Sat, 0-Valid-Sat, 1-Valid-Sat, and Lin-Sat}\footnote{We use \textsc{Lin-Sat} to refer to the satisfiability of systems of linear equations. In Schaefer's formulation, this is over $\ZZ_2$, while in $d$-valued CSPs, \textsc{Lin-Sat} extends to systems of linear/affine equations modulo $d$.}, and NP-completeness otherwise. However, when classical assignments are replaced by quantum observables, this can change both the satisfiability and the computational complexity of CSP instances. An instance in the operator-valued setting may admit a solution even when no classical assignment exists, and the existence of such solutions may depend on the dimension of the underlying Hilbert space~\cite{atserias2017, cleve2017, slofstra2019, slofstra2020}. 

The motivation for studying operator-valued CSPs originates in part from quantum contextuality. A paradigmatic example is the Mermin--Peres magic square~\cite{mermin1990, peres1990}, which is a system of linear equations over $\ZZ_2$ that admits no classical solution, yet can be satisfied by quantum observables acting on a finite-dimensional Hilbert space. This, in turn, relates to natural computational questions, and motivates studying the complexity of operator satisfiability as an analogue of Schaefer's classical dichotomy \cite{atserias2017, schaefer1978}. More recently,  Bulatov and \v{Z}ivn\'{y}  \cite{bulatov2025} characterised three kinds of satisfiability gaps, where 
\begin{itemize}
    \item a gap of the first kind occurs when an instance is classically unsatisfiable but admits an operator solution on a finite-dimensional Hilbert space;
    \item a gap of the second kind occurs when an instance is classically unsatisfiable but admits an operator solution on an infinite-dimensional Hilbert space;
    \item a gap of the third kind occurs when an instance has no finite-dimensional operator solution but admits an infinite-dimensional operator solution.
\end{itemize}
Interestingly, while there are no satisfiability gaps of any kind for the classes of polynomial-time satisfiable formulas \textsc{2-Sat, Horn-Sat, Dual-Horn-Sat, 0-Valid-Sat, 1-Valid-Sat}~\cite{atserias2017, bulatov2025}, in general \textsc{Lin-Sat} exhibits satisfiability gaps of the first~\cite{ciardo2026, frembs2026, qassim2020, debruyn2026} and second kind~\cite{slofstra2024} for all prime $p$. For $p=2$, it is furthermore known that \textsc{Lin-Sat} exhibit satisfiability gaps of all three kinds~\cite{slofstra2020}, and it remains an open question whether satisfiability gaps of the third kind exists for \textsc{Lin-Sat} over $\mathbb Z_p$ for prime $p>2$.

The existence of satisfiability gaps for \textsc{Lin-Sat} demonstrates that operator satisfiability does not always coincide with classical satisfiability. This inspires a separate but related question---what is the computational complexity of deciding whether a given CSP instance admits an operator-valued solution? The computational complexity of operator satisfiability can be considerably greater than the corresponding classical complexity. In particular, deciding the existence of a finite-dimensional operator solution for \textsc{Lin-Sat}, without a bound on the dimension, is undecidable but in RE, and is further conjectured to be $\mathrm{RE}$-complete over $\mathbb Z_2$~\cite{paddock2025}. Even when the Hilbert-space dimension is fixed, operator satisfiability over $\mathbb Z_2$ has been proved to be $\mathrm{ETR}$-complete when the dimension is divisible by $4$~\cite{dawar2026}.

\paragraph*{Our contributions} 
Against this background, the central motivation for this paper is to identify an ``island of tractability'', where the question of operator satisfiability  remains decidable in polynomial time, despite the hardness of the general problem. The tractable regime we shall study arises from a natural structural condition in physics, namely that of \emph{commutation relations}. Rather than classifying operators as simply commutative or non-commutative, we shall consider the case where operators commute up to a phase factor, \textit{i.e.}~a complex number of modulus one. Commutation relations of the form \(UV=\omega VU\), where \(\omega\) is a prescribed phase factor, play a fundamental role in quantum physics, a paradigmatic example being the Weyl form of the canonical commutation relations \cite{derezinski2013mathematics}. 

To this end, we restrict our attention to \textsc{Lin-Sat($\mu$)}, where the question of operator satisfiability for a system of linear equations over $\mathbb Z_d$, for arbitrary $d$, is also additionally constrained by a prescribed commutation matrix $\mu$. This  parallels the construction of commutation groups~\cite{abramsky2026}, which identifies a highly tractable fragment in contrast to solution groups~\cite{cleve2017}. In the same spirit, although operator satisfiability is highly intractable in general, we show that \textsc{Lin-Sat($\mu$)} remains a computationally efficient class that persists over every $\mathbb Z_d$.

In detail, our first contribution is a polynomial-time decision procedure for \textsc{Lin-Sat($\mu$)} over $\mathbb Z_d$ for every $d\geq2$. The procedure establishes a connection between operator satisfiability of linear constraint systems and words in the commutation group $\mathsf G(\mu)$ by characterising the phases arising from relations among the equations of the system. The criterion also shows that allowing infinite-dimensional solutions does not enlarge this fragment: every satisfiable instance has a finite-dimensional solution. The accompanying existence proof does not establish a polynomial-time construction of a succinct witnessing assignment. Our second contribution provides this constructive strengthening for prime moduli: for every prime $p$, we give a polynomial-time algorithm for \textsc{Lin-Sat($\mu$)} over $\mathbb Z_p$ that not only decides operator satisfiability but also, whenever a solution exists, constructs a satisfying operator assignment, specified succinctly by Pauli labels and phases, of minimum dimension among Pauli realisations. This constructive algorithm extends to composite $d$ in the special case of a single equation. As our third contribution, we provide a polynomial-time construction of contextual words, represented by products and binary-encoded powers, certifying genuine non-classicality in the sense of satisfiability gaps.

\paragraph*{Paper structure}
\cref{Section: Problem formulation} defines a notion of operator satisfiability for \textsc{Lin-Sat($\mu$)}. Then, \cref{Section: Characterising the kernel relations} relates \textsc{Lin-Sat($\mu$)} to commutation groups and kernel relations, laying the groundwork for the polynomial-time decision procedure over arbitrary composite $\mathbb Z_d$ presented in \cref{Section: Z_d system of quations}. \cref{Section: Main proofs over Zp} strengthens the result for prime moduli by providing an alternative decision procedure that also constructs witnessing operator assignments in polynomial time. \cref{Section: satisfiability gaps and contextual words} establishes the connection between operator satisfiability and contextual words, from which we derive an efficient algorithm for constructing contextual word certificates whenever an instance is classically unsatisfiable but admits an operator solution. We conclude in \cref{Section: Conclusion} with a discussion of future research directions. Appendix~\ref{Appendix: Z_d single linear equation} supplements \cref{Section: Main proofs over Zp} by extending its constructive procedure to a single linear equation over any $\ZZ_d$.

\paragraph*{Related work}
Operator satisfiability of constraint systems is closely connected to the study of non-local games. Cleve and Mittal~\cite{cleve2014} characterised perfect quantum strategies for binary constraint-system games in terms of operator assignments satisfying the corresponding constraints, while Ji~\cite{ji2013} investigated the complexity of quantum satisfiability and introduced locally commutative reductions for transferring classical reductions to the operator setting. For systems of linear equations, Cleve, Liu and Slofstra~\cite{cleve2017} related perfect strategies for linear-system games to representations of an associated solution group: finite-dimensional operator solutions correspond to perfect tensor-product strategies, while possibly infinite-dimensional operator solutions characterise perfect commuting-operator strategies. This subsequently led to strong separations between the different operator models and to undecidability results for linear-system games~\cite{slofstra2019,slofstra2020}. 

On existence of satisfiability gaps in linear constraint systems, Qassim and Wallman~\cite{qassim2020} proved that satisfiability gaps of the first kind can be obtained with generalised Pauli operators in every even dimension, while no such gap can arise from generalised Pauli operators in odd dimension. Independent results from Ciardo~\cite{ciardo2026}, van Dobben de Bruyn~\cite{debruyn2026}, and Frembs~\cite{frembs2026} further establish satisfiability gaps of the first kind for all prime $p$. Moreover, Slofstra and Zhang~\cite{slofstra2024} construct linear systems over $\mathbb Z_p$, and show that for any prime $p$, the system has no classical solution but admits a possibly infinite-dimensional operator solution. This establishes gaps involving the commuting-operator model, and hence settles the existence of second-kind satisfiability gaps over $\mathbb Z_p$.

\section{Problem formulation}
\label{Section: Problem formulation}
\paragraph*{Linear Constraint Systems} 
The problem $\operatorname{CSP}(\Gamma)$ is the decision problem whose input consists of a finite set of variables together with constraints whose relations are drawn from $\Gamma$, and whose task is to determine whether the resulting instance is satisfiable~\cite{feder1998,jeavons1998}. But as we are primarily concerned with \textsc{Lin-Sat} over $\mathbb Z_d$, it is useful to introduce an equivalent formulation of $\operatorname{CSP}(\Gamma)$ tailored to this setting. Let $\Gamma$ be the constraint language consisting of the finitary relations over $\mathbb Z_d$ induced by mod-$d$-linear equations. Each mod-$d$-linear equation $E_t$ naturally determines a relation $R_t\in\Gamma$ consisting of precisely those tuples that satisfy $E_t$, and hence may be viewed as a constraint in the standard CSP formalism.

\begin{definition}[Linear Constraint Systems over $\mathbb Z_d$]
\label{Definition: Modular-linear Equation}
    Let
    $$
        \mathcal E = \{E_1, \dots, E_n\}
    $$
    be a finite family of modular-linear equations in the variables $X = \{ x_1, \ldots , x_{\ell} \}$ over $\mathbb Z_d$. Each equation $E_t$ has the form
    $$
        \sum_{i=1}^{\ell} a_{t_i}x_i=b_t
        \pmod d.
    $$
    The scope of $E_t$ is denoted as
    $
        \operatorname{supp}(E_t)
        :=
        \{\, i \in \{1, \dots, \ell\}: a_{t_i} \neq 0 \,\}.
    $
\end{definition}

\paragraph*{Operator CSPs} 
An operator CSP instance over $\mathbb Z_d$ relaxes an ordinary CSP by replacing scalar assignments with operator assignments $\{U_i\}$ satisfying $U_i^d=I$. For systems of linear equations modulo $d$, the corresponding operator constraints are obtained via the natural multiplicative lift: a linear equation
$$
    E_t := \sum_{i=1}^\ell a_{t_i} x_i = b_t \pmod d
$$
is replaced by
$$
    E_t' := 
    \omega^{\sum a_{t_i}x_i}= \omega^{b_t},
    \qquad \omega=e^{2\pi i/d},
$$
so the ordinary $d$-valued CSP is therefore equivalent to 
\begin{equation} 
    \prod_{i=1}^{\ell}\bigl(\omega^{x_i}\bigr)^{a_{t_i}}
    =
    \omega^{b_t}, \qquad t = 1, \ldots , n.
\end{equation}
The corresponding operator-CSP question is then whether there exist operators $U_1,\dots,U_\ell$ such that
\begin{equation}
\label{Equation: multiplicative_d_valued_linear_constraint}
    \widehat{E}_t :=
    \prod_{i=1}^\ell U_i^{a_{t_i}}=\omega^{b_t} I,
\end{equation}
where the operators appearing in common constraints are required to commute~\cite{atserias2017, cleve2014, qassim2020}. 

We refine this to require prescribed commutation relations as follows.

\begin{definition}[Finite $\mathbb Z_d$-operator satisfiability under prescribed commutation relations]
    Let $d\geq 2$, let
    $$
        \omega=e^{2\pi i/d},
    $$
    and let $X = \{x_1, \dots, x_\ell\}$ be a finite set of variables. Let
    $$
        \mu:=(\mu_{ij})_{i,j=1}^{\ell}
    $$
    be an $\ell \times \ell$ alternating matrix over $\mathbb Z_d$; that is,
    $$
        \mu_{ii}=0
        \qquad\text{and}\qquad
        \mu_{ji}=-\mu_{ij} \in \mathbb Z_d
    $$
    for all $i,j$. Additionally, let
    $
        \mathcal E = \{E_1, \dots, E_n\}
    $
    be a finite family of modular-linear equations in the variables $X$ over $\mathbb Z_d$ by \cref{Definition: Modular-linear Equation}.
     
    We say that $\mathcal E$ is finitely \emph{$\mathbb Z_d$-operator-satisfiable conditioned on $\mu$} if and only if $\mu$ is compatible with the local commutativity requirements of $\mathcal E$, namely,
    $$
        \mu_{ij}=0
        \qquad
        \text{whenever }
        i,j\in\operatorname{supp}(E_t),
    $$
    and there exist a non-zero finite-dimensional complex Hilbert space $\mathcal H$ and unitary operators
    $$
        U_1, \dots, U_\ell \in \mathcal U(\mathcal H)
    $$
    such that the following conditions hold:
    \begin{enumerate}
        \item the operators realise the prescribed commutation relations:
        $$
            U_iU_j
            =
            \omega^{\mu_{ij}}U_jU_i
            \qquad
            \text{for all }i,j;
        $$

        \item each $U_i$ has order dividing $d$:
        $$
            U_i^d=I
            \qquad
            \text{for every }i;
        $$
    
        \item every equation $E_t$ in $\mathcal E$ is simultaneously satisfied:
        $$
            \widehat{E}_t(U_1, \dots, U_\ell) = \omega^{b_t}I \qquad \text{for every } t,
        $$
        where $\widehat{E}_t$ denotes the natural multiplicative lift of $E_t$, by \cref{Equation: multiplicative_d_valued_linear_constraint}.
    \end{enumerate}
\end{definition}

Classical satisfiability means solvability of the underlying linear
system $A^{\mathsf T}x=b$ over $\mathbb Z_d$.

\paragraph*{Input and output conventions}
An instance is specified by $d$, the coefficient matrix $A\in\mathbb Z_d^{\ell\times n}$, the right-hand side $b\in\mathbb Z_d^n$, and the alternating matrix $\mu\in\mathbb Z_d^{\ell\times\ell}$. We encode $d$ and all matrix and vector entries in binary. Polynomial-time bounds refer to the total encoded input size; bounds stated in arithmetic operations count operations in $\mathbb Z_d$, each of which has bit complexity polynomial in $\log d$. Constructed Pauli assignments are represented by their labels and scalar phases, rather than by their full matrices. Contextual words are represented by products and binary-encoded powers; for fixed $d$, these words can also be expanded in polynomial time.

\section{Commutation groups and the kernel relations}
\label{Section: Characterising the kernel relations}
Commutation groups provide a natural setting for studying the commutation relations encoded by $\mu$, independently of any particular operator representation. In this section, we make use of commutation groups to derive the kernel relations and characterise the associated function $\kappa$. Informally, $\kappa$ keeps track of the phase acquired when a word is reduced according to the commutation relations specified by $\mu$. For detailed analysis of commutation groups and contextual words, we refer the reader to~\cite{abramsky2026}. For convenience, we reproduce the central construction of commutation groups below. Throughout this section, $\mu$ is alternating and compatible with the local commutativity requirements of $\mathcal E$: $\mu_{ij}=0$ whenever $i,j\in\operatorname{supp}(E_t)$ for some $t$.

\begin{definition}
    A commutation group $\mathsf{G}(\mu) \coloneq \langle \mathscr{X} \sqcup \mathbb{Z}_d \mid R_G \rangle$ is specified by a finite generating set $\mathscr{X} = \{g_1, \dots, g_\ell\}$, together with an alternating commutator function $\mu : \mathscr{X}^2 \to \mathbb{Z}_d$. It is subject to the following relations, where $J_k$ is the generator corresponding to $k \in \mathbb{Z}_d$:
    \begin{itemize}
        \item $R_\mu \coloneq \{ xy \doteq J_{\mu(x,y)} \, yx \mid x,y \in \mathscr{X}\}$;
        \item $R_J \coloneq \{J_0 \doteq 1\} \cup \{J_kJ_{k'} \doteq J_{k + k'} \mid k, k' \in \mathbb{Z}_d\} \cup \{xJ_k \doteq J_kx \mid x \in \mathscr{X}, k \in \mathbb{Z}_d\}$;
        \item $R_d \coloneq \{ x^d \doteq 1 \mid x \in \mathscr{X}\}$;
        \item $R_G = R_\mu \cup R_J \cup R_d$.
    \end{itemize}
\end{definition}

We write $J:=J_1$, so that $J_k=J^k$. The function $\mu$ is skew-symmetric, so that $\mu(x,y) = k$ implies $\mu(y,x) = -k$, and hence $yx \doteq J_{\mu(y, x)} xy = J_{-k} xy$. The values $\mu(x,y)$ encode phase factors arising from exchanging generators, capturing the obstructions to commutativity. 

\begin{lemma}[Kernel relations and scalarity]
\label{Lemma: kernel and scalarity}
    Let 
    $$
        \mathcal E = \{ E_1, \dots, E_n \}
    $$
    be a system of linear equations in the generators $\mathscr{X} = \{g_1, \dots, g_\ell\}$ over $\mathbb Z_d$, and let
    $$
            A=
            \begin{pmatrix}
                a_1 & \cdots & a_n
            \end{pmatrix}
            \in \mathbb Z_d^{\ell\times n},
        $$
    where each $a_t \in \mathbb Z_d^\ell$ is a vector that records the number of times each generator $g_i$ occurs in equation $E_t$. Additionally, let all generators $g_1, \dots, g_\ell$ over $\mathbb Z_d$ commute up to a scalar factor recorded in the commutator function $\mu: \mathscr{X}^2 \to \mathbb{Z}_d$.
    
    For every
    $$
        y=(y_1, \dots, y_n)^{\mathsf T} \in \ker A,
    $$
    the word
    $$
        W_y
        :=
        \widehat E_1^{\,y_1}\cdots
        \widehat E_n^{\,y_n}
        \in \mathsf{G}(\mu)
    $$
    evaluates to a unique scalar $J_{\kappa(y)}$, for some $\kappa(y) \in \mathbb Z_d$. This defines a map
    $$
        \kappa: \ker A \longrightarrow \mathbb Z_d,
        \qquad y \longmapsto \kappa(y).
    $$
\end{lemma}

\begin{proof}
    Choose representatives $A_{it},y_t\in\{0,\ldots,d-1\}$. The total number of occurrences of $g_i$ in $W_y$ is
    $$
        N_i=\sum_{t=1}^n A_{it}y_t.
    $$
    Since $y\in\ker A$, we have $N_i\equiv(Ay)_i=0\pmod d$. Reordering the word into generator order accumulates only central phase factors, and each resulting power $g_i^{N_i}$ is the identity. Hence
    $$
        W_y\doteq J_{\kappa(y)}
    $$
    for some $\kappa(y)\in\mathbb Z_d$, uniquely determined by the normal-form theorem for $\mathsf G(\mu)$~\cite[Proposition~7]{abramsky2026}.
\end{proof}

\begin{lemma}[Additivity of  $\kappa$]
\label{Lemma: Equation relation phase}
    Under the standing local-compatibility assumption, suppose additionally that
    $$
        \mu A = 0.
    $$
    Then, the map
    $$
        \kappa: \ker A \longrightarrow \mathbb Z_d
    $$
    is additive.
\end{lemma}

\begin{proof}
    Each equation word $\widehat E_t$ is defined by a column $a_t$ of $A$,
    $$
        \widehat E_t = \prod_{i=1}^\ell g_i^{A_{it}}.
    $$
    Local compatibility implies that the generators occurring in $\widehat E_t$ commute. Consequently,
    $$
        \widehat E_t^{\,d}
        =\left(\prod_{i=1}^\ell g_i^{A_{it}}\right)^d
        =\prod_{i=1}^\ell g_i^{dA_{it}}
        =1.
    $$
    Thus powers of each equation word depend only on their exponents modulo $d$.

    For equation words $\widehat E_t, \widehat E_s$, moving every generator in $\widehat E_s$ past every generator in $\widehat E_t$ gives
    $$
        \begin{aligned}
            \widehat E_s\widehat E_t
                &= J_{\sum_{i,j}A_{is}\mu_{ij}A_{jt}} \widehat E_t\widehat E_s \\
                &= J_{a_s^\top\mu a_t}\widehat E_t\widehat E_s.
        \end{aligned}
    $$
    Since $\mu A=0$, we have $\mu a_t=0$ for every column $a_t$ of $A$. Hence all equation words $\widehat E_t$ pairwise commute in $\mathsf{G}(\mu)$. 

    Write $[r]_d\in\{0,\ldots,d-1\}$ for the standard representative of $r$ modulo $d$, and choose standard representatives of the coordinates of $y,y'\in\ker A$. Then
    $$
        W_{y+y'}
        \;=\; \prod_{t=1}^n
           \widehat E_t^{\,[y_t+y_t']_d} 
        \;=\; \prod_{t=1}^n
           \widehat E_t^{\,y_t+y_t'} 
        \;=\; \left(\prod_{t=1}^n \widehat E_t^{\,y_t}\right)
           \left(\prod_{t=1}^n \widehat E_t^{\,y_t'}\right) 
        \;=\; W_yW_{y'}.
    $$
    Here $y+y'$ on the left is computed in $\mathbb Z_d^n$, while $y_t+y_t'$ in the exponents denotes integer addition. The second equality uses $\widehat E_t^{\,d}=I$, and the third uses pairwise commutativity of the equation words.
    
    By the definition of $\kappa$ and the generators $J$ in $\mathsf{G}(\mu)$,
    $$
        J_{\kappa(y+y')}
        =
        J_{\kappa(y)}J_{\kappa(y')}
        =
        J_{\kappa(y)+\kappa(y')}.
    $$
    Hence
    $$
        \kappa(y+y')
        =
        \kappa(y)+\kappa(y')
        \pmod d.
    $$
\end{proof}

\begin{proposition}
\label{Proposition: Computing kappa polytime}
    Under the standing local-compatibility assumption, $\kappa(y)$ can be computed in polynomial time from $\mu$, $A$, and $y$ using $O(n\ell^2)$ arithmetic operations in $\mathbb Z_d$.
\end{proposition}

\begin{proof}
    Fix the ordering $g_1<\cdots<g_\ell$ used to define normal forms in $\mathsf G(\mu)$, and let $\check\mu$ denote the lower-triangular part of $\mu$. By Abramsky et al.~\cite[Proposition 7]{abramsky2026}, the commutation group $\mathsf G(\mu)$ admits the linear-algebraic description
    $$
        \mathbb Z_d\times\mathbb Z_d^\ell,
    $$
    with multiplication
    $$
        (k,r) \cdot (l,s)
        =
        \left(
            k+l+r^{\mathsf T} \check\mu s,\,
            r+s
        \right).
    $$
    Here $(k,r)$ represents the normal form
    $$
        J^k g_1^{r_1}\cdots g_\ell^{r_\ell}.
    $$
    
    Let
    $$
        y = (y_1, \dots, y_n)^{\mathsf T} \in \ker A,
    $$
    and let $a_t \in \mathbb Z_d^\ell$ be the exponent vector of the equation word
    $$
        \widehat E_t := \prod_{i=1}^\ell g_i^{a_{t_i}}.
    $$
    Since the generators occurring within each equation commute, the factor $\widehat E_t^{\,y_t}$ has normal form
    $$
        (0,y_ta_t).
    $$
    
    We may therefore compute the normal form of
    $$
        W_y
        =
        \widehat E_1^{\,y_1}\cdots
        \widehat E_n^{\,y_n}
    $$
    without expanding any of the powers. Starting from
    $$
        k^{(0)}=0,
        \qquad
        r^{(0)}=0,
    $$
    for $t=1, \dots, n$ set
    $$
        k^{(t)}
        =
        k^{(t-1)}
        +
        \left(r^{(t-1)}\right)^{\mathsf T}
        \check\mu\,
        (y_ta_t)
        \pmod d,
    $$
    and
    $$
        r^{(t)}
        =
        r^{(t-1)}+y_ta_t
        \pmod d.
    $$
    By the multiplication rule above,
    $$
        \widehat E_1^{\,y_1}\cdots
        \widehat E_t^{\,y_t}
        =
        J_{k^{(t)}}
        g_1^{r^{(t)}_1}\cdots g_\ell^{r^{(t)}_\ell}.
    $$
    
    Since $y\in\ker A$,
    $$
        r^{(n)}
        =
        \sum_{t=1}^n y_ta_t
        =
        Ay
        =
        0.
    $$
    Hence
    $$
        W_y
        \doteq
        J_{k^{(n)}},
    $$
    and therefore, by the definition of $\kappa$,
    $$
        \kappa(y)=k^{(n)}.
    $$
    
    Each iteration requires one bilinear-form evaluation
    $$
        r^{\mathsf T}\check\mu s,
    $$
    which uses $O(\ell^2)$ arithmetic operations in $\mathbb Z_d$. Thus $\kappa(y)$ is computable using
    $$
        O(n\ell^2)
    $$
    arithmetic operations. Since each operation has bit complexity polynomial in $\log d$, this is polynomial time in the encoded input size.
\end{proof}

\section{$\mathbb Z_d$-operator satisfiability under prescribed commutation relations}
\label{Section: Z_d system of quations}
We now give a polynomial-time decision procedure for operator satisfiability over $\mathbb Z_d$ under prescribed commutation relations. After checking local compatibility, the procedure separates the problem into two algebraic consistency checks. First, the condition $\mu A=0$ ensures that every equation word is central in the commutation group $\mathsf{G}(\mu)$, so that it can evaluate to a scalar. Then, we check that every relation among the equations, represented by vectors $y \in \ker A$, assigns the same scalar phase in two ways: the phase $y^{\mathsf T}b$ prescribed by the right-hand sides must agree with the intrinsic commutation phase $\kappa(y)$. From the previous section where we characterised the behaviours of $\kappa(y)$, it is enough to test this equality on a generating set for $\ker A$. If both conditions hold, the prescribed phases define a character on the central subgroup generated by $J$ and the equation words; the induced-representation construction then proves the existence of a finite-dimensional operator assignment extending this character.

Before we present the technical details, it is important to distinguish this polynomial-time decision procedure from the explicit witnessing assignment in \cref{Lemma: Central phase extension} below. Under the normal-form description, the underlying set of $\mathsf{G}(\mu)$ is identified with $\mathbb Z_d\times\mathbb Z_d^\ell$, equipped with the twisted multiplication given above. Thus the commutation group contains $d^{\ell+1}$ elements. A direct implementation of the coset construction may therefore have to enumerate up to all $d^{\ell+1}$ group elements in order to determine the cosets of $H$ and choose their representatives. Moreover, the resulting representation has dimension $N = \frac{|\mathsf{G}(\mu)|}{|H|}$, which can itself be exponential in $\ell$. This direct induced-representation construction therefore does not establish a polynomial-time procedure for producing a succinct witnessing assignment. The dimension alone does not preclude such a procedure, as the Pauli constructions below illustrate.

\begin{lemma}[Extending prescribed central phases, standard representation theory]
\label{Lemma: Central phase extension}
    Let $G$ be a finite group and let $H$ be a central subgroup of $G$. Suppose that
    $$
        \chi:H\longrightarrow\mathbb C^\times
    $$
    is a homomorphism whose values have unit modulus. Then there exists a finite-dimensional unitary group homomorphism
    $$
        \rho:G\longrightarrow U(\mathcal H)
    $$
    such that
    $$
        \rho(h)=\chi(h)I
    $$
    for every $h\in H$.
\end{lemma}

\begin{proof}
    Let $r_1,\ldots,r_N$ be representatives for the cosets of $H$ in $G$, and let $\mathcal H$ have orthonormal basis $\ket{1},\ldots,\ket{N}$. For $g\in G$, define
    $$
        \rho(g)\ket{j}:=\chi(h)\ket{k}
        \qquad\text{when }gr_j=r_kh,\quad h\in H.
    $$

    To check multiplicativity, write $g_2r_j=r_kh_2$ and $g_1r_k=r_mh_1$, with $h_1,h_2\in H$. Then
    $$
        g_1 g_2 r_j = g_1(r_k h_2) = (g_1 r_k) h_2 = r_m h_1 h_2. 
    $$
    Therefore by definition,
    $$
        \rho(g_1g_2)\ket{j} = \chi(h_1 h_2)\ket{m} = \chi(h_1)\chi(h_2)\ket{m},
    $$
    with the last equality following from $\chi$ as a homomorphism.
    
    On the other hand,
    $$
        \begin{aligned}
            \rho(g_1)\rho(g_2)\ket{j} 
                &= \rho(g_1)\bigl(\chi(h_2)\ket{k}\bigr) \\
                &= \chi(h_2) \chi(h_1)\ket{m} \\
                &= \chi(h_1) \chi(h_2)\ket{m}.
        \end{aligned}
    $$
    Hence, $\rho(g_1g_2)\ket{j} = \rho(g_1)\rho(g_2)\ket{j}$ for every basis vector $j$, so $\rho$ is also a homomorphism. Additionally, since $\chi(h)$ has unit modulus, each $\rho(g)$ is unitary. 
    
    Now let $h\in H$. Since $H$ is central,
    $$
        hr_j=r_jh
    $$
    for every $j$. Therefore
    $$
        \rho(h)\ket{j}
        =
        \chi(h)\ket{j},
    $$
    and so
    $$
        \rho(h)=\chi(h)I.
    $$
\end{proof}

\begin{theorem}[Operator satisfiability over $\mathbb Z_d$ with prescribed commutation relations]
\label{Theorem: General composite decision}
    Let
    $$
        \mathcal E = \{E_1, \dots, E_n\}
    $$
    be a finite system of modular-linear equations over $\mathbb Z_d$, with coefficient matrix
    $$
        A=
        \begin{pmatrix}
            a_1 & \cdots & a_n
        \end{pmatrix}
        \in\mathbb Z_d^{\ell\times n}
    $$
    and right-hand side
    $$
        b=(b_1, \dots, b_n)^{\mathsf T} \in \mathbb Z_d^n.
    $$
    Let $\mu$ be a prescribed commutation matrix compatible with the local commutativity requirements of the equations.
    
    Then $\mathcal E$ is finitely operator-satisfiable conditioned on $\mu$ if and only if both of the following conditions hold over $\mathbb Z_d$:
    $$
        \mu A=0,
    $$
    and
    $$
        y^{\mathsf T}b=\kappa(y)
        \qquad
        \text{for every }y\in \ker A,
    $$
    where $\kappa$ is defined in \cref{Lemma: kernel and scalarity}.
\end{theorem}

\begin{proof}
    Suppose first that $\mathcal E$ has an operator solution
    $$
        U_1, \dots, U_\ell
    $$
    realising $\mu$.
    
    Since every equation evaluates to a scalar, it commutes with every
    generator. Commuting $U_i$ through the equation with exponent vector
    $a_t$ gives
    $$
        U_i\widehat E_t
        =
        \omega^{(\mu a_t)_i}
        \widehat E_tU_i.
    $$
    Hence
    $$
        \mu a_t=0
    $$
    for every $t$, and therefore
    $$
        \mu A=0.
    $$
    
    Now let $y$ be an arbitrary vector in $\ker A$. By \cref{Lemma: kernel and scalarity},
    $$
        W_y
        :=
        \widehat E_1^{\,y_1}\cdots
        \widehat E_n^{\,y_n}
        \doteq
        J_{\kappa(y)}
    $$
    in $\mathsf{G}(\mu)$. So by the definition of $\kappa$, we can write
    $$
        W_y(U_1, \dots, U_\ell)
        =
        \omega^{\kappa(y)}I.
    $$
    
    On the other hand, under the satisfying operator assignment,
    $$
        \widehat E_t(U_1, \dots, U_\ell)
        =
        \omega^{b_t}I.
    $$
    Therefore
    $$
        \begin{aligned}
            W_y(U_1, \dots, U_\ell)
            &=
            \prod_{t=1}^n
            \left(\omega^{b_t}I\right)^{y_t} \\
            &=
            \omega^{y^{\mathsf T}b}I.
        \end{aligned}
    $$
    Therefore, as $\omega$ is a primitive $d$-th root of unity, it must be the case that
    $$
        y^{\mathsf T}b=\kappa(y)
        \pmod d.
    $$
    This proves necessity.
    
    Conversely, suppose that over $\mathbb Z_d$,
    $\mu A=0$, and
    $y^{\mathsf T}b=\kappa(y)$ for every $y \in \ker A$.
    
    Let
    $$
        H
        :=
        \langle
            J, \widehat E_1, \dots, \widehat E_n
        \rangle
    $$
    be the subgroup of $\mathsf{G}(\mu)$ generated by the central phase and the equation words. Since $\mu A=0$, each $\widehat E_t$ is central, and hence $H$ is a central subgroup of $\mathsf{G}(\mu)$.
    
    We define
    $$
        \chi:H\longrightarrow\mathbb C^\times
    $$
    by requiring
    $$
        \chi(J)=\omega,
        \qquad
        \chi(\widehat E_t)=\omega^{b_t}.
    $$
    Since $\omega=e^{2\pi i/d}$, $\chi$ has unit modulus. It remains to check that $\chi$ is a well-defined homomorphism that respects all relations in $H$ before we can appeal to \cref{Lemma: Central phase extension}.
    
    To this end, local compatibility gives $\widehat E_t^{\,d}=1$ for every $t$, as in the proof of \cref{Lemma: Equation relation phase}. Since $H$ is central and $J^d=1$, all relations in $H$ can be expressed in the form
    $$
        J^q
        \widehat E_1^{\,y_1}\cdots
        \widehat E_n^{\,y_n}
        =
        I,
    $$
    with $q\in\mathbb Z_d$ and $y\in\mathbb Z_d^n$. The normal form of this relation first implies that its total generator exponent vector vanishes, so
    $$
        Ay=0,\qquad y\in\ker A.
    $$
    By \cref{Lemma: kernel and scalarity}, the product of equation words is therefore $J_{\kappa(y)}$, and the relation implies
    $$
        q+\kappa(y)=0\pmod d.
    $$

    Additionally by assumption, we have
    $$
        \kappa(y)=y^{\mathsf T}b,
    $$
    so
    $$
        q+y^{\mathsf T}b=0.
    $$
    Hence, 
    $$
        \chi(J^q
        \widehat E_1^{\,y_1}\cdots
        \widehat E_n^{\,y_n})
        =
        \omega^q
        \prod_{t=1}^n
        \left(\omega^{b_t}\right)^{y_t}
        =
        1
        = 
        \chi(I).
    $$
    Therefore the prescribed values of $\chi$ respect every relation in $H$, and $\chi$ is also a well-defined homomorphism.
    
    Then by \cref{Lemma: Central phase extension}, there exists a finite-dimensional unitary group homomorphism
    $$
        \rho: \mathsf{G}(\mu) \longrightarrow U(\mathcal H)
    $$
    such that
    $$
        \rho(h)=\chi(h)I
    $$
    for every $h\in H$. Setting
    $$
        U_i:=\rho(g_i),
    $$
    the defining relations of $\mathsf{G}(\mu)$ are preserved by the homomorphism $\rho$. Therefore
    $$
        U_iU_j
        =
        \omega^{\mu_{ij}}U_jU_i
    $$
    and
    $$
        U_i^d=I.
    $$
    Moreover,
    $$
        \widehat E_t(U_1, \dots, U_\ell)
        =
        \rho(\widehat E_t)
        =
        \chi(\widehat E_t)I
        =
        \omega^{b_t}I.
    $$
    Thus $\mathcal E$ is finitely operator-satisfiable conditioned on $\mu$.
\end{proof}

\begin{corollary}[Finite-dimensional sufficiency]
\label{Corollary: Finite dimensional sufficiency}
    A modular-linear system over $\mathbb Z_d$ with prescribed commutation matrix $\mu$ admits a unitary operator solution on a  Hilbert space if and only if it admits one on a finite-dimensional  Hilbert space. In particular, this prescribed-commutation fragment admits no satisfiability gaps of the third kind.
\end{corollary}

\begin{proof}
    The necessity argument in \cref{Theorem: General composite decision} applies without any assumption on the dimension of the Hilbert space. Thus any operator solution satisfies the criterion of that theorem, whose sufficiency proof constructs a finite-dimensional solution. The converse is immediate.
\end{proof}

\begin{corollary}[Polynomial-time decision procedure]
\label{Corollary: General composite polynomial time}
    Operator satisfiability of modular-linear systems over $\mathbb Z_d$ under prescribed commutation relations can be decided in time polynomial in the encoded input size, with $d$ supplied in binary.
\end{corollary}

\begin{proof}
    First check local compatibility: for each equation $E_t$, verify that $\mu_{ij}=0$ for every $i,j\in\operatorname{supp}(E_t)$. If this fails, reject the instance. This requires at most $O(n\ell^2)$ entry checks.

    Next compute $\mu A$. If $\mu A\neq0$, \cref{Theorem: General composite decision} implies that the instance is unsatisfiable.

    Suppose now that $\mu A=0$. A generating set for
    $$
        \ker A=\{y\in\mathbb Z_d^n:Ay=0\}
    $$
    can be computed in polynomial bit complexity by taking an integer lift of $A$, computing its Smith normal form with unimodular transformation matrices, and solving the resulting diagonal congruences modulo $d$ using gcd computations. Reducing the transformation matrices modulo $d$ preserves their invertibility. This produces at most $n$ generators and requires no factorisation of $d$.

    By \cref{Lemma: Equation relation phase}, $\kappa$ is additive. It is therefore sufficient to check
    $$
        y^{\mathsf T}b=\kappa(y)
    $$
    on these generators. For each generator, the dot product uses $O(n)$ arithmetic operations, while \cref{Proposition: Computing kappa polytime} computes $\kappa(y)$ using $O(n\ell^2)$ arithmetic operations in $\mathbb Z_d$. Thus the phase checks use $O(n^2\ell^2)$ arithmetic operations in total. Each has bit complexity polynomial in $\log d$, so all conditions of \cref{Theorem: General composite decision} can be checked in polynomial time in the encoded input size.
\end{proof}

\section{Constructive decision procedure for a system of linear equations over $\mathbb Z_p$}
\label{Section: Main proofs over Zp}
The previous section gives a polynomial-time decision procedure, but its induced-representation argument does not establish a polynomial-time construction of a succinct witnessing assignment. In this section, we give an alternative algorithm for prime $p$ that also constructs such an assignment, represented by Pauli labels and phases, in polynomial time. To obtain this constructive strengthening, we search for solutions within the generalised Pauli operators. This is a useful choice because it allows us to appeal to the construction of Sarkar and Yoder~\cite[Section~5, Theorem~5.4]{sarkar2024_composite}, which gives Pauli labels of minimal dimension realising an arbitrary alternating commutation matrix over $\mathbb Z_p$. 

Restricting to Pauli operators imposes no additional assumption
over $\mathbb Z_p$: \cref{Theorem: Polynomial-time} shows that
every instance admitting an operator solution with prescribed
commutation matrix $\mu$ also admits a Pauli solution with the
same commutation matrix.
The general argument relies on the primality of $p$, but a similar result for composite $d$ can be proved in the single-equation case using a one-column Smith reduction. We defer the technical details for the composite-$d$ extension to Appendix~\ref{Appendix: Z_d single linear equation}.

\subsection{Overview of the constructive procedure}
The argument proceeds in two stages. First, we identify the compatibility condition that must hold for a system of linear equations to evaluate to a scalar under a fixed Pauli realisation. This is then lifted from a particular choice of Pauli operators to the prescribed commutation structure itself: over $\mathbb Z_p$, the existence of some Pauli realisation in which all equations evaluate to scalars is equivalent to
$$
    \mu A=0.
$$
Following this, it remains only to match the scalar values from the operator-evaluation with the prescribed right-hand side scalar values. We show how changing the phases of the individual Pauli generators changes only the scalar phase of each equation, reducing this final step to solving a linear system over $\mathbb Z_p$. Together, we show that these results yield the polynomial-time decision procedure, and also reason that the construction of Pauli realisations is of minimum dimension.

As defined in previous sections, we let $\widehat{E}_t$ denote the multiplicative lift of the linear equation $E_t$ modulo $p$, in the form
$$
    \widehat{E}_t := \prod_{i=1}^\ell g_i^{a_{t_i}}.
$$
The associated exponent vector $a_t \in \mathbb Z_p^\ell$ records how many times each generator $g_i$ occurs in $\widehat{E}_t $. 

\subsection{Technical details}

\begin{lemma}[Normalised Pauli representatives]
\label{lem:pauli-normalisation}
    Let $d\geq 2$, let $\omega=e^{2\pi i/d}$, and define
    $$
        X\ket{j}=\ket{j+1},
        \qquad
        Z\ket{j}=\omega^j\ket{j},
    $$
    where indices are taken modulo $d$.
    For a label
    $$
        v=(\alpha,\beta)\in\mathbb Z_d^{2m},
    $$
    represent each coordinate $\alpha_j,\beta_j\in\mathbb Z_d$ by its unique integer in $\{0,\ldots,d-1\}$, and put
    $$
        P(v)=\bigotimes_{j=1}^m X^{\alpha_j}Z^{\beta_j},
        \qquad
        q(v)=\sum_{j=1}^m\alpha_j\beta_j.
    $$
    Define
    $$
        D(v)=
        \begin{cases}
            P(v), & d \text{ odd},\\[2pt]
            e^{\pi i q(v)/d}P(v), & d \text{ even}.
        \end{cases}
    $$
    Then:
    \begin{enumerate}
        \item $D(v)^d=I$.
        \item For $w=(\alpha',\beta')$,
        $$
            D(v)D(w)
            =
            \omega^{\,\beta\cdot\alpha'-\beta'\cdot\alpha}
            D(w)D(v).
        $$
        Equivalently, the commutation exponent is
        $v^{\mathsf T}\Lambda w$, where
        $$
            \Lambda=
            \begin{pmatrix}
                0 & -I_m\\
                I_m & 0
            \end{pmatrix}.
        $$
        \item Every unitary scalar multiple $U$ of $P(v)$ satisfying
        $U^d=I$ has the form
        $$
            U=\omega^sD(v)
        $$
        for a unique $s\in\mathbb Z_d$.
    \end{enumerate}
    Moreover, a scalar multiple of $P(v)$ is scalar if and only if $v=0$.
\end{lemma}

\begin{proof}
    Since $ZX=\omega XZ$, by induction on $r$ we have
    $$
        (X^\alpha Z^\beta)^r
        = \omega^{\alpha\beta\binom{r}{2}}
          X^{r\alpha}Z^{r\beta}.
    $$
    and hence
    $$
        P(v)^d
        =
        \omega^{\binom{d}{2}q(v)}I.
    $$
    For odd $d$, the exponent is divisible by $d$, so $P(v)^d=I$.
    For even $d$,
    $$
        P(v)^d=(-1)^{q(v)}I,
    $$
    and hence
    $$
        D(v)^d
        =
        e^{\pi i q(v)}(-1)^{q(v)}I
        =
        I.
    $$
    This proves the first assertion.
    
    The relation $ZX=\omega XZ$ also gives
    $$
        P(v)P(w)
        =
        \omega^{\,\beta\cdot\alpha'-\beta'\cdot\alpha}
        P(w)P(v).
    $$
    Multiplication by scalar phases leaves this relation unchanged, proving the second assertion.
    
    For the third assertion, write $U=\lambda D(v)$. Since $U^d=D(v)^d=I$, we have $\lambda^d=1$. Thus $\lambda=\omega^s$ for a unique $s\in\mathbb Z_d$.
    
    Finally, if $P(v)$ is scalar, its action on the computational basis forces $\alpha=0$. Its diagonal entries are then $\omega^{\beta\cdot j}$, which are independent of $j$ only if $\beta=0$. The converse is immediate.
\end{proof}

\begin{corollary}[Scalar equation phases]
\label{cor:scalar-equation-phases}
    Let $U_1,\ldots,U_\ell$ be Pauli operators with labels $v_1,\ldots,v_\ell\in\mathbb Z_d^{2m}$, normalised so that $U_i^d=I$, and let
    $$
        V=\begin{pmatrix}v_1&\cdots&v_\ell\end{pmatrix}.
    $$
    Let
    $$
        A=\begin{pmatrix}a_1&\cdots&a_n\end{pmatrix}
        \in\mathbb Z_d^{\ell\times n}
    $$
    be the coefficient matrix of a system of modular-linear equations, with multiplicative lifts
    $$
        \widehat E_t(U_1,\ldots,U_\ell)
        =
        \prod_{i=1}^{\ell}U_i^{A_{it}}.
    $$
    Suppose that the operators occurring in each equation commute pairwise. Then every equation evaluates to a scalar if and only if
    $$
        VA=0.
    $$
    Whenever this holds, there are unique $c_t\in\mathbb Z_d$ such that
    $$
        \widehat E_t(U_1,\ldots,U_\ell)=\omega^{c_t}I
        \qquad (t=1,\ldots,n).
    $$
\end{corollary}

\begin{proof}
    Multiplication of Pauli operators adds their labels, so the label of $\widehat E_t(U_1,\ldots,U_\ell)$ is $Va_t$. By Lemma~\ref{lem:pauli-normalisation}, this operator is scalar if and only if $Va_t=0$. Applying this to every equation gives the equivalence with $VA=0$.
    
    Moreover, local commutativity and the normalisation $U_i^d=I$ imply
    $$
        \widehat E_t(U_1,\ldots,U_\ell)^d
        =
        \prod_{i=1}^{\ell}U_i^{dA_{it}}
        =
        I.
    $$
    Thus, whenever the equation value is scalar, it is a $d$-th root of unity times the identity. Since $\omega$ is primitive, the corresponding exponent $c_t\in\mathbb Z_d$ is unique.
\end{proof}

In the remainder of this section we specialise to $d=p$ prime. Whenever we construct a Pauli-label matrix $V$, we choose the operator representatives
$$
    U_i:=D(Ve_i),\qquad i=1,\ldots,\ell,
$$
where $e_i$ is the $i$-th standard basis vector. By \cref{lem:pauli-normalisation}, these representatives satisfy $U_i^p=I$ and realise the commutation matrix $V^{\mathsf T}\Lambda V$. The same convention, with $p$ replaced by $d$, is used in Appendix~\ref{Appendix: Z_d single linear equation}.

We first recall a representation-independent necessary condition, valid for every modulus $d\geq2$, before giving the Pauli construction over $\mathbb Z_p$.

\begin{lemma}
\label{Lemma: Commutation scalarity necessity}
    Let $d\geq2$ and $\omega=e^{2\pi i/d}$. Let
    $$
        \mathcal E = \{E_1, \dots, E_n\}
    $$
    be a finite system of modular-linear equations over $\mathbb Z_d$, and let
    $$
        A=
        \begin{pmatrix}
            a_1 & \cdots & a_n
        \end{pmatrix}
        \in \mathbb Z_d^{\ell\times n},
    $$
    where each $a_t \in \mathbb Z_d^\ell$ records the number of times each generator $g_i$ occurs in equation $E_t$. Let $\mu$ be a commutation matrix that is compatible with the local commutativity requirements of $\mathcal E$. If every equation in $\mathcal E$ can evaluate to a scalar simultaneously by a unitary realisation of $\mu$, then it must be the case that
    $$
        \mu A = 0.
    $$
\end{lemma}

\begin{proof}
    Suppose there exists a unitary realisation $U_1,\dots,U_\ell$ of $\mu$ such that, for each $t=1,\dots,n$, the operator 
    $$
        \widehat E_t(U_1, \dots, U_\ell)
    $$
    is scalar. Then, $\widehat E_t(U_1, \dots, U_\ell)$ commutes with every $U_j$. Using the prescribed commutation relations,
    $$
        U_jU_i=\omega^{\mu_{ji}}U_iU_j,
    $$
    commuting $U_j$ through $\widehat E_t$ gives
    $$
    U_j\widehat E_t
    =
    \omega^{(\mu a_t)_j} 
    \widehat E_tU_j.
    $$
    Since $\widehat E_t$ is scalar, the phase on the right-hand side must be trivial. Hence
    $\mu a_t=0$.
    
    Furthermore, this holds for every $\widehat E_t$ (and hence every column $a_t$ of $A$). Therefore
    $$
        \mu A=0.
    $$
\end{proof}

\begin{proposition}[Simultaneous operator satisfiability up to a scalar]
\label{Proposition: Simultaneous operator realisation up to scalar}
    Let $p$ be prime, let $A\in\mathbb Z_p^{\ell\times n}$ be the coefficient matrix of $\mathcal E$, and let $\mu$ be an alternating matrix compatible with its local commutativity requirements. There exists a Pauli realisation of $\mu$ in which every equation in $\mathcal E$ evaluates to a scalar if and only if
    $$
        \mu A=0.
    $$
    Moreover, when this condition holds, such a realisation on $m=\tfrac12\operatorname{rank}\mu$ qudits can be constructed in polynomial time.
\end{proposition}

\begin{proof}
    Necessity follows from \cref{Lemma: Commutation scalarity necessity}. For sufficiency, suppose that $\mu A=0$. 
    By the symplectic construction of Sarkar and Yoder~\cite[Section~5, Theorem~5.4]{sarkar2024_composite}, we can compute a matrix
    $$
        V\in\mathbb Z_p^{2m\times\ell},
        \qquad \mu=V^{\mathsf T}\Lambda V,
        \qquad 2m=\operatorname{rank}\mu.
    $$
    Here $\Lambda$ is the standard symplectic matrix from \cref{lem:pauli-normalisation}. Since
    $$
        2m=\operatorname{rank}\mu\leq\operatorname{rank}V\leq2m,
    $$
    $V$ has full row rank. 
    Now we use that $\mathbb Z_p$ is a field. Since $\operatorname{rank}V=\operatorname{rank}\mu$, the rank--nullity theorem gives
    $$
        \dim\ker V
        =\ell-\operatorname{rank}V
        =\ell-\operatorname{rank}\mu
        =\dim\ker\mu.
    $$
    Together with $\ker V\subseteq\ker\mu$, this implies $\ker V=\ker\mu$. Hence $\mu A=0$ implies $VA=0$. This dimension argument does not extend to modules over $\mathbb Z_d$ for composite $d$.

    Set $U_i=D(Ve_i)$. By \cref{lem:pauli-normalisation}, these operators satisfy $U_i^p=I$ and realise $\mu$; by \cref{cor:scalar-equation-phases}, every equation evaluates to a scalar. If $\mu=0$, we take $m=0$ and the zero label map, giving scalar operators on $\mathbb C$.

    Over $\mathbb Z_p$, symplectic elimination computes $V$ using $O(\ell^3)$ arithmetic operations, while checking $\mu A=0$ uses $O(n\ell^2)$. Hence the construction takes polynomial time in the encoded input size.
\end{proof}

From this realisation criterion, we can efficiently determine whether a system of linear equations $\mathcal E$ can be simultaneously satisfied up to a collection of scalars. When scalarity is possible, it then remains to account for the residual phase freedom of the Pauli representatives, to see when the equations in $\mathcal E$ can evaluate to the \emph{desired} scalar values prescribed by the right-hand sides. This is captured by the following lemma.

\begin{lemma}[Residual phase freedom]
\label{Lemma: Residual phase freedom}
    Fix a Pauli realisation $U_1, \dots, U_\ell$ of $\mu$. Let 
    $$
        \mathcal E = \{E_1, \dots, E_n\}
    $$
    be a finite system of modular-linear equations over $\mathbb Z_p$, and let
    $$
        A=
        \begin{pmatrix}
            a_1 & \cdots & a_n
        \end{pmatrix}
        \in \mathbb Z_p^{\ell\times n},
    $$
    where each $a_t \in \mathbb Z_p^\ell$ records the number of times each generator $g_i$ occurs in equation $E_t$.
    
    For any choice of global-phases $s = (s_1, \dots, s_\ell)^\mathsf{T} \in \mathbb Z_p^\ell$, under the transformation
    $$
        U_i \mapsto U_i' = \omega^{s_i}U_i,
        \qquad s_i\in\mathbb Z_p,
    $$
    the rephased operators $U_1',\ldots,U_\ell'$ realise the same commutation matrix $\mu$:
    $$
        U_i'U_j'=\omega^{\mu_{ij}}U_j'U_i'
        \qquad\text{for all }i,j.
    $$
    Moreover, for every $t=1,\ldots,n$,
    $$
        \widehat{E}_t(U_1', \dots, U_\ell')
        =
        \omega^{s^{\mathsf T}a_t} \cdot
        \widehat{E}_t(U_1, \dots, U_\ell).
    $$
\end{lemma}

\begin{proof}
    Assume we have a list of Pauli matrices $U_1, \dots, U_\ell$ realising the commutation matrix $\mu$. The transformation
    $$
        U_i \mapsto U_i' = \omega^{s_i}U_i,
        \qquad s_i\in\mathbb Z_p,
    $$
    preserves all commutation relations involving $U_i$, since the factors $\omega^{s_i}$ are central scalars. Thus $U_1', \dots, U_\ell'$ is also a valid realisation of the commutation matrix $\mu$.

    Since each $\widehat{E}_t$ is a product of the generators, changing the phase of $U_i$ contributes a factor of $\omega^{s_i}$ for each occurrence of $U_i$ in $\widehat{E}_t$. Hence the total additional phase is determined by the number of times that each generator occurs in $\widehat{E}_t$. Therefore, since $a_t$ records these occurrences,
    $$
        \widehat{E}_t(U_1', \dots, U_\ell')
        =
        \omega^{s^{\mathsf T}a_t} \cdot
        \widehat{E}_t(U_1, \dots, U_\ell).
    $$
    
    Thus, relative to a fixed Pauli realisation, the effect of the residual phase freedom is completely determined by the linear term $s^\mathsf{T} a_t$.
\end{proof}

As a direct consequence of the results above, $\mathbb Z_p$-operator satisfiability under prescribed commutation relations is polynomial-time decidable via the following algorithm. 

\begin{theorem}
\label{Theorem: Polynomial-time}
    The operator satisfiability of a finite family of modular-linear equations over $\mathbb Z_p$ under prescribed commutation relations is polynomial-time decidable. Whenever the instance is satisfiable, a satisfying Pauli assignment, represented by labels and phases, can be constructed in polynomial time.
\end{theorem}

\begin{proof}
    Given finite system of modular-linear equations over $\mathbb Z_p$,
    $$
        \mathcal E = \{E_1, \dots, E_n\},
    $$
    and 
    $$
        A=
        \begin{pmatrix}
            a_1 & \cdots & a_n
        \end{pmatrix}
        \in \mathbb Z_p^{\ell\times n},
    $$
    first check local compatibility and reject the instance if it fails. We then compute $\mu A$ in polynomial time. By \cref{Lemma: Commutation scalarity necessity}, if $\mu A \neq 0$, we can instantly conclude that equations in $\mathcal E$ are not simultaneously operator satisfiable. Otherwise, use the polynomial-time constructive algorithm in \cref{Proposition: Simultaneous operator realisation up to scalar} to generate Pauli labels and phases specifying operators realising $\mu$.
    
    We evaluate the equations using Pauli labels and integer phase exponents modulo $2p$, taking $e^{\pi i/p}$ as the phase generator. Multiplication uses modular arithmetic, and binary-encoded powers are evaluated by repeated squaring. Thus the equation phases are computed exactly in polynomial time without constructing full operator matrices. Suppose for $t=1, \dots, n$,
    $$
        \widehat{E}_t(U_1, \dots, U_\ell)= \omega^{c_t} I.
    $$
    We know from \cref{Lemma: Residual phase freedom} that changing the phases of the Pauli representatives by a vector
    $s \in \mathbb{Z}_p^\ell$
    changes the evaluation of each $\widehat{E}_t$ by 
    $\omega^{s^\mathsf{T} a_t}$.
    So if the desired right-hand sides are
    $$
        b = (b_1, \dots, b_n)^\mathsf{T},
    $$
    satisfiability then reduces to finding such an $s \in \mathbb{Z}_p^\ell$ such that
    $$
        A^\mathsf{T}s=b-c.
    $$
   
    It remains to show that restricting to rephasings of this chosen realisation does not lose any satisfying assignments. Suppose that the instance admits an arbitrary operator solution realising $\mu$. By \cref{Theorem: General composite decision},
    $$
        y^{\mathsf T}b=\kappa(y)
        \qquad
        \text{for every }y\in\ker A.
    $$
    On the other hand, our chosen Pauli realisation satisfies the commutation and power relations defining $\mathsf G(\mu)$, and its equation values are $\omega^{c_t}I$. Evaluating the kernel word $W_y$ in this realisation therefore gives
    $$
        \omega^{y^{\mathsf T}c}I
        =
        W_y(U_1,\ldots,U_\ell)
        =
        \omega^{\kappa(y)}I.
    $$
    Hence $y^{\mathsf T}c=\kappa(y)$ for every $y\in\ker A$, and thus
    $$
        y^{\mathsf T}(b-c)=0
        \qquad
        \text{for every }y\in\ker A.
    $$
    We have the standard orthogonality identity
    $$
        (\ker A)^\perp=\operatorname{im}A^{\mathsf T}.
    $$
    This identity also holds over $\mathbb Z_d$, as shown in \cref{Lemma: Classical consistency relations}. Consequently, $b-c=A^{\mathsf T}s$ for some $s\in\mathbb Z_p^\ell$, and the corresponding rephasing of the chosen Pauli realisation satisfies all the prescribed equations. Conversely, any solution of this linear system gives a satisfying operator assignment by \cref{Lemma: Residual phase freedom}. Thus the instance is operator-satisfiable if and only if $A^{\mathsf T}s=b-c$ is solvable.

    This is a classical linear system over $\mathbb Z_p$, solvable in polynomial time. Hence the procedure decides operator satisfiability and, when satisfiable, produces a succinct Pauli assignment in time polynomial in the encoded input size.
\end{proof}

Finally, we note that the operator-satisfiability procedure yields a minimum-dimensional Pauli realisation, whenever the system of linear equations is simultaneously satisfiable.

\begin{corollary}[Minimum-dimensional satisfying Pauli realisation]
\label{Corollary: Minimal Pauli realisation}
    Whenever an instance as in \cref{Theorem: Polynomial-time} is
    operator-satisfiable, the resulting operator assignment may be chosen to be a
    minimum-dimensional satisfying Pauli realisation on
    $m=\tfrac12\operatorname{rank}\mu$ qudits, of Hilbert-space dimension $p^m$.
\end{corollary}

\begin{proof}
    Any Pauli realisation on $k$ qudits has a label matrix $W$ satisfying $\mu=W^{\mathsf T}\Lambda_kW$, so $\operatorname{rank}\mu\leq2k$. The construction in \cref{Proposition: Simultaneous operator realisation up to scalar} attains this bound, and the rephasing used to satisfy the equations does not change the dimension. When $\mu=0$, zero qudits give a one-dimensional scalar realisation.
\end{proof}

\section{Satisfiability gaps and contextual words}
\label{Section: satisfiability gaps and contextual words}
To round out the discussion, we come back to satisfiability gaps and relate them to contextual words in commutation groups. Contextual words provide algebraic witnesses of contextuality within a commutation group. Informally, a contextual word is assembled from the generators in such a way that every generator occurs a multiple of $d$ times and would therefore cancel under any classical assignment. The word also admits a valid bracketing, ensuring that its evaluation uses only products of commuting subwords. Nevertheless, after applying the prescribed phase-commutation relations, the word evaluates to a non-trivial central phase $J^k$, with $k \neq 0$. It is precisely this discrepancy that witnesses contextuality. We recall the formal definitions below and refer to~\cite{abramsky2026} for a detailed treatment.

\begin{definition}
\label{Definition:contextual_words}
    A \emph{contextual word} in $\mathsf{G}(\mu)$ is a triple $(w,\beta,k)$ such that:
    \begin{itemize}
        \item $w \in \mathscr{X}^+$;
        \item each generator appears in $w$ a multiple of $d$ times;
        \item \emph{(well-definedness)}: $\beta$ is a bracketing witnessing that $w \in \mathsf{C}(\mu)$;
        \item $w \doteq J_k$ with $k \neq 0$.
    \end{itemize}
\end{definition}

The condition for well-definedness requires contextual words to be formed only from products of generators which can be locally evaluated in valid contexts. To this end, $\mathsf{C}(\mu)$ consists precisely of those elements that can be assembled from the generators by iteratively multiplying only pairs of words that commute in $\mathsf{G}(\mu)$.

\begin{definition}[Bracketing]
\label{Definition:bracketing}
    A bracketing $\beta$ is defined inductively by
    $$
        \beta \in \mathsf{BE} \coloneq x \mid (\beta_1\beta_2),
    $$
    and induce a word via a map $\partial : \mathsf{BE} \to \mathscr{X}^+$ given by $$ \partial(x) = x, \quad \partial((\beta_1\beta_2)) = \partial(\beta_1)\partial(\beta_2). $$
\end{definition}
A bracketing $\beta$ witnesses that a word $w$ lies in $\mathsf{C}(\mu)$ if it specifies such an iterated construction of $w$, with each intermediate product between subwords that commute in $\mathsf{G}(\mu)$. Concretely, writing $w = \partial(\beta)$, the bracketing $\beta$ is a witness if, for every sub-expression $(\beta_1 \beta_2)$ occurring in $\beta$, with $u = \partial(\beta_1)$ and $v = \partial(\beta_2)$, the elements $u$ and $v$ are compatible, i.e.\ $uv \doteq vu$ in $\mathsf{G}(\mu)$.

\paragraph*{Constructing contextual witnesses}
We are now in a position to show that whenever an instance of \textsc{Lin-Sat($\mu$)} over $\mathbb Z_d$ is operator satisfiable but not classically satisfiable, the resulting discrepancy give rise to a contextual word. This word provides an explicit certificate of the genuinely non-classical behaviour of the instance and can be constructed in polynomial time. An immediate corollary is that \textsc{Lin-Sat($\mu$)} admits no satisfiability gap of the first kind when $d$ is odd, owing to the non-existence of contextual words in odd characteristic~\cite{abramsky2026}. This conclusion is consistent with the earlier observation of Qassim and Wallman~\cite{qassim2020}. Our restriction is to prescribed scalar commutation relations. By contrast, van Dobben de Bruyn et al.~\cite{debruyn2026} obtain satisfiability gaps over odd primes by adjoining polynomial phase operators to the generalised Pauli group. Their constraint systems remain linear, but the operator relations lie outside the scalar-commutation fragment considered here.

Returning to the construction itself, we first establish the following lemma concerning classical systems of linear equations over $\mathbb Z_d$.

\begin{lemma}[Classical consistency and kernel relations]
\label{Lemma: Classical consistency relations}
    Let
    $$
        A\in\mathbb Z_d^{\ell\times n},
        \qquad
        b\in\mathbb Z_d^n.
    $$
    The classical linear system
    $$
        A^{\mathsf T}x=b
    $$
    over $\mathbb Z_d$ has a classical solution if and only if
    $$
        y^{\mathsf T}b=0
    $$
    for every $y \in \ker A$. Additionally, whenever $A^{\mathsf T}x=b$ has no classical solution over $\mathbb Z_d$, we can construct a vector $y \in \ker A$ in polynomial time such that
    $$
        y^{\mathsf T}b\neq0.
    $$
\end{lemma}

\begin{proof}
    The forward direction is immediate. If $A^{\mathsf T}x=b$ has a classical solution, then for every $y \in \ker A$,
    $$
        y^{\mathsf T}b
        =
        y^{\mathsf T}A^{\mathsf T}x
        =
        (Ay)^{\mathsf T}x
        =
        0.
    $$
    
    For the converse, first take a Smith normal form of $A$ to give us invertible matrices $P$ and $Q$ over $\mathbb Z_d$ such that
    $$
        PAQ=D,
    $$
    where
    $$
        D=
        \begin{pmatrix}
            \delta_1 \\
            & \ddots \\
            && \delta_r\\
            &&&0
        \end{pmatrix}.
    $$
    Additionally, over $\mathbb Z_d$, because every element is associate to a divisor of $d$, we can normalise the non-zero diagonal entries of $D$ by absorbing suitable units into $P$ or $Q$, so that each $\delta_i$ divides $d$.
    
    Writing
    $$
        b' := Q^{\mathsf T}b,
        \qquad
        x' := (P^\mathsf T)^{-1}x,
        \qquad
        y' := Q^{-1}y,
    $$
    the system $A^{\mathsf T}x=b$ is solvable if and only if $D^{\mathsf T}x'=b'$ is solvable. Therefore, if the latter system is unsatisfiable, then either there exists
    $i>r$ such that
    $$
        b'_i\neq0,
    $$
    or there exists $i\le r$ such that
    $$
        \delta_i\nmid b'_i.
    $$
    
    In the first case, set
    $$
        y':=e_i.
    $$
    Then we have
    $$
        Dy'=0,
        \qquad
        (y')^{\mathsf T}b'=b'_i\neq0.
    $$
    
    In the second case, set
    $$
        y':=\frac{d}{\delta_i}e_i.
    $$
    Then
    $$
        Dy'
        =
        \delta_i\frac{d}{\delta_i}e_i
        =
        de_i
        =
        0
    $$
    in $\mathbb Z_d$. Furthermore,
    $$
        (y')^{\mathsf T}b'
        =
        \frac{d}{\delta_i}b'_i.
    $$
    If this were zero modulo $d$, then
    $$
        d\mid\frac{d}{\delta_i}b'_i
        \qquad
        \Longrightarrow 
        \qquad
        \delta_i\mid b'_i,
    $$
    contrary to assumption. Hence
    $$
        (y')^{\mathsf T}b'\neq0.
    $$
    
    In either case, define
    $$
        y:=Qy'.
    $$
    Then
    $$
        Ay
        =
        AQy'
        =
        P^{-1}Dy'
        =
        0,
    $$
    while
    $$
        y^{\mathsf T}b
        =
        (y')^{\mathsf T}Q^{\mathsf T}b
        =
        (y')^{\mathsf T}b'
        \neq0.
    $$
    Since all required matrices and vectors are obtained from the Smith-normal-form computation, the construction takes polynomial time in the encoded input size.
\end{proof}

\begin{proposition}[Satisfiability gaps and contextual words]
\label{proposition: satisfiability gaps and contextual words}
    Let
    $$
        \mathcal E = \{E_1, \dots, E_n\}
    $$
    be a finite system of modular-linear equations over $\mathbb Z_d$, with coefficient matrix
    $$
        A=
        \begin{pmatrix}
            a_1 & \cdots & a_n
        \end{pmatrix}
        \in\mathbb Z_d^{\ell\times n}
    $$
    and right-hand side
    $$
        b=(b_1, \dots, b_n)^{\mathsf T} \in \mathbb Z_d^n.
    $$
    Let $\mu$ be a prescribed commutation matrix compatible with the local commutativity requirements of the equations.
    
    If $\mathcal E$ is finitely operator-satisfiable over $\mathbb Z_d$, conditioned on $\mu$, but classically unsatisfiable, then we can construct a contextual-word certificate $(w,\beta,k)$ in polynomial time in the encoded input size, with $w$ represented by products and binary-encoded powers and $\beta$ by a bracketing with shared subexpressions.
\end{proposition}

\begin{proof}
    By \cref{Lemma: Classical consistency relations}, classical unsatisfiability gives a vector $y\in\ker A$ with $y^{\mathsf T}b\neq0$, computable in polynomial time. Using the standard non-negative representatives of the exponents, set
    $$
        w:=\widehat E_1^{\,y_1}\cdots\widehat E_n^{\,y_n},
        \qquad k:=y^{\mathsf T}b.
    $$
    Local compatibility permits an admissible bracketing of each equation word. Moreover, operator satisfiability implies $\mu A=0$ by \cref{Theorem: General composite decision}, so every equation word is central in $\mathsf G(\mu)$. Their powers can therefore be combined using an admissible bracketing $\beta$, omitting empty factors.

    Since $Ay=0$, each generator occurs in $w$ a multiple of $d$ times. By \cref{Lemma: kernel and scalarity,Theorem: General composite decision},
    $$
        w\doteq J_{\kappa(y)}=J_k,
        \qquad k=y^{\mathsf T}b\neq0.
    $$
    In particular, $w$ is non-empty, and $(w,\beta,k)$ is a contextual-word certificate.

    Both $w$ and $\beta$ have polynomial-size descriptions: binary-encoded powers can be bracketed by repeated squaring, sharing repeated subexpressions in a directed acyclic graph. Thus the whole certificate is constructible in polynomial time. The certificate can also be verified in polynomial time by computing the normal form at each node of the directed acyclic graph, checking commutativity at each product node, and checking that the root has zero exponent vector and central phase $J_k$ with $k\neq0$. The exponent vectors also record generator multiplicities modulo $d$. For fixed $d$, the powers and their bracketings can also be expanded in polynomial time.
\end{proof}

\section{Concluding remarks}
\label{Section: Conclusion}
In this paper, we worked with a restricted fragment of operator satisfiability controlled by scalar commutation relations, and showed that the complexity of operator satisfiability for \textsc{Lin-Sat($\mu$)} can be isolated as an ``island of tractability'' within a very hard problem. Specifically, this amounts to a polynomial-time decision procedure over $\mathbb Z_d$ for every $d\geq2$. The criterion also excludes satisfiability gaps of the third kind within this fragment. When the modulus is prime, we give an alternative algorithm that also constructs a succinct witnessing assignment in polynomial time; the constructive result additionally extends to a single linear equation over composite $\mathbb Z_d$. Further, we showed that every satisfiability gap of the first kind in this fragment admits a contextual-word witness of the discrepancy between classical and operator satisfiability. Whenever an instance exhibits a satisfiability gap of the first kind, such a contextual witness, represented by products and binary-encoded powers, can be constructed in time polynomial in the encoded input size. 

By adjoining polynomial phase operators to the generalised Pauli group, van Dobben de Bruyn et al.~\cite{debruyn2026} obtain satisfiability gaps of the first kind for linear constraint systems over odd primes. Such gaps are excluded by prescribed scalar commutation relations, but become possible with more general operator relations. This raises the question of whether larger ``islands of tractability'' can be identified by generalizing commutation groups.

\bibliography{bibfile}

\appendix
\section{Constructive decision procedure for a single linear equation over \texorpdfstring{$\mathbb Z_d$}{Zd}}
\label{Appendix: Z_d single linear equation}
Throughout this appendix, the prescribed alternating matrix $\mu$ is assumed compatible with the local commutativity requirements of the equations under consideration.

For prime $p$, the construction in \cref{Section: Main proofs over Zp} uses a symplectic factorisation $\mu=V^{\mathsf T}\Lambda V$ with $\operatorname{rank}V=\operatorname{rank}\mu$. Over a field, this implies $\ker V=\ker\mu$, so $\mu A=0$ entails $VA=0$. Over composite $\mathbb Z_d$, this rank argument no longer applies: the requirement that the labels annihilate the equation vectors can conflict with their prescribed symplectic pairings. The following example shows that $\mu A=0$ need not suffice for a realisation by standard $d$-level Pauli operators in which all equations are scalar.

Consider the reduced instance over $\mathbb Z_4$ given by
$$ 
    \mu = \begin{pmatrix}
        0 & 2 \\
        -2 & 0
    \end{pmatrix},
    \quad
    A = \begin{pmatrix}
        2 & 0 \\
        0 & 2
    \end{pmatrix}.
$$
For any number $m$ of qudits and $V = (y_1, y_2) \in \mathbb Z_4^{2m \times 2}$, the scalarity condition $VA=0$ requires
$$
    2y_1=2y_2=0,
$$
forcing both labels to have only even entries and hence
$$
    y_1^{\mathsf T}\Lambda y_2=0.
$$
On the other hand, realising the prescribed commutation matrix $\mu$ would require $y_1^{\mathsf T}\Lambda y_2=2$, giving a contradiction for every $m$. Nevertheless, ordinary qubit Pauli operators $X_2,Z_2$ give an
operator solution with both right-hand sides zero: $X_2^2=Z_2^2=I$ and $X_2Z_2=-Z_2X_2$. Their orders divide $4$, and their commutation phase is $-1=i^2$, as required. Thus this instance admits a qubit Pauli solution, but no solution by tensor products of the standard shift and clock operators for four-level systems, even allowing scalar phase factors. The obstruction concerns this particular Pauli structure, whose labels lie in $\mathbb Z_4^{2m}$, rather than the dimension of the Hilbert space: indeed, $X_2\otimes I_2,Z_2\otimes I_2$ give an operator solution on a four-dimensional Hilbert space.

For a single equation, however, all such non-invertible factors can be isolated in one coordinate using Smith reduction and handled explicitly, which is the construction developed below. Therefore, most of the argument from \cref{Section: Main proofs over Zp} carries over unchanged: \cref{lem:pauli-normalisation}, \cref{cor:scalar-equation-phases}, and \cref{Lemma: Commutation scalarity necessity} do not require $d$ to be prime. What is new in this section for a single linear equation over $\mathbb Z_d$ is that \cref{Proposition: Composite single equation realisation} replaces \cref{Proposition: Simultaneous operator realisation up to scalar} by providing the required Pauli realisation over composite $\mathbb Z_d$, while \cref{Lemma: Composite phase adjustment} replaces the phase-adjustment argument of \cref{Lemma: Residual phase freedom}. The proof of \cref{Proposition: Composite single equation realisation} again appeals to Sarkar and Yoder~\cite[Theorem~5.4]{sarkar2024_composite}, whose construction, although applied over $\mathbb Z_p$ in \cref{Section: Main proofs over Zp}, holds more generally over $\mathbb Z_d$ for arbitrary $d\geq 2$. Finally, \cref{Corollary: Composite single equation decision} supplies the completeness argument and combines these results into a polynomial-time constructive algorithm for a single equation over arbitrary $\mathbb Z_d$.

\subsection{Technical details}
\begin{lemma}[One-column reduction over $\mathbb Z_d$]
\label{Lemma: One column reduction}
    Let $\widehat{E}$ be a linear equation over $\mathbb Z_d$, involving the generators $g_1, \dots, g_\ell$.
    Let
    $$
        a=(a_1, \dots, a_\ell)^{\mathsf T} \in \mathbb Z_d^\ell,
    $$ 
    record the number of times each generator $g_i$ occurs in $\widehat{E}$, and suppose that $a \neq 0$. Choose integer representatives
    $\widetilde a_1, \dots, \widetilde a_\ell$ of the entries of $a$, and let
    $$
        \delta: = \gcd(\widetilde a_1, \dots, \widetilde a_\ell).
    $$
    Then one can construct, in polynomial time, an invertible matrix
    $T \in \mathbb Z_d^{\ell \times \ell}$
    such that
    $$
        T^{-1}a=\delta e_1.
    $$
\end{lemma}

\begin{proof}
    Apply the one-column Smith-normal-form algorithm over $\mathbb Z$ to the integer vector
    $$
        \widetilde a
        =
        (\widetilde a_1, \dots, \widetilde a_\ell)^{\mathsf T}.
    $$
    This produces a unimodular, invertible, matrix
    $P \in \mathbb Z^{\ell \times \ell}$
    such that
    $$
        P\widetilde a=\delta e_1.
    $$
    Since $P$ is unimodular, $\det P=\pm1$. Reducing $P$ modulo $d$ therefore gives an invertible matrix
    $$
        \overline P \in \mathbb Z_d^{\ell \times \ell}.
    $$
    Setting
    $$
        T:=\overline P^{-1}
    $$
    gives
    $$
        T^{-1}a=\delta e_1
    $$
    over $\mathbb Z_d$.
    
    The construction can be carried out using $\ell-1$ extended-gcd reductions, and hence runs in polynomial time.
\end{proof}

\begin{lemma}[Form of the transformed commutation matrix]
\label{lem:composite-transformed-mu}
    Let $\widehat{E}$ be a linear equation over $\mathbb Z_d$ in the generators $g_1, \dots, g_\ell$, and let
    $$
        a\in\mathbb Z_d^\ell
    $$ 
    record the number of times each generator $g_i$ occurs in $\widehat{E}$.
    Let $\mu\in \mathbb Z_d^{\ell \times \ell}$ be a commutation matrix satisfying
    $$
        \mu a=0.
    $$
    Suppose that $a\neq0$, and let $T$ and $\delta$ be as in \cref{Lemma: One column reduction}, so that
    $$
        T^{-1}a=\delta e_1,
    $$
    and define
    $$
        \mu':=T^{\mathsf T}\mu T.
    $$
    Set
    $$
        u:=\gcd(d,\delta),
        \qquad
        h:=\frac{d}{u}.
    $$
    Then $\mu'$ has the form
    $$
        \mu'
        =
        \begin{pmatrix}
            0 & h b^{\mathsf T}\\
            -hb & B
        \end{pmatrix},
    $$
    for some $b\in\mathbb Z_d^{\ell-1}$ and some $(\ell-1)\times(\ell-1)$ commutation matrix $B$.
\end{lemma}

\begin{proof}
    Since
    $$
        a=T(\delta e_1),
    $$
    the assumption $\mu a=0$ gives
    $$
        0
        =
        T^{\mathsf T}\mu a
        =
        T^{\mathsf T}\mu T(\delta e_1)
        =
        \delta\mu'e_1.
    $$
    Thus every entry in the first column of $\mu'$ is annihilated by $\delta$.

    The elements of $\mathbb Z_d$ annihilated by $\delta$ are precisely the multiples of
    $$
        h=\frac{d}{\gcd(d,\delta)}.
    $$
    To see this, recall that $u:=\gcd(d,\delta)$, so $u$ divides both $d$ and $\delta$. Therefore, write
    $$
        \delta=u\delta',
        \qquad
        d=uh.
    $$

    For an integer representative $x$ of an element of $\mathbb Z_d$,
    $$
        \delta x\equiv0\pmod d
        \iff uh\mid u\delta'x
        \iff h\mid\delta'x
        \iff h\mid x,
    $$
    where the last equivalence uses $\gcd(\delta',h)=1$.
    Hence every entry in the first column of $\mu'$ is a multiple of $h$. Since $\mu'$ is alternating, the same is true of its first row. Therefore
    $$
        \mu'
        =
        \begin{pmatrix}
            0 & h b^{\mathsf T}\\
            -hb & B
        \end{pmatrix}
    $$
    for some $b\in\mathbb Z_d^{\ell-1}$, where $B$ is again alternating.
\end{proof}

\begin{proposition}[Realisability up to scalar over composite $d$, parallels \cref{Proposition: Simultaneous operator realisation up to scalar}]
\label{Proposition: Composite single equation realisation}
    Let $\widehat{E}$ be a linear equation over $\mathbb Z_d$ in the generators $g_1, \dots, g_\ell$.
    Let
    $$
        a\in\mathbb Z_d^\ell
    $$
    record the number of times each generator $g_i$ occurs in $\widehat{E}$, and let $\mu \in \mathbb Z_d^{\ell \times \ell}$ be an alternating matrix compatible with the local commutativity requirements of this equation. 
    
    There exists a realisation of $\mu$ in which the linear equation over $\mathbb Z_d$ evaluates to a scalar if and only if 
    $$
        \mu a=0.
    $$
    Additionally, whenever $\mu a = 0$, one can construct, in polynomial time, a Pauli-label matrix $V$ such that
    $$
        V^{\mathsf T}\Lambda V=\mu
    $$
    and
    $$
        Va=0.
    $$
    Note that \cref{cor:scalar-equation-phases} applies unchanged over $\mathbb Z_d$. Hence, the linear equation with exponent vector $a$ evaluates to a scalar in the corresponding Pauli realisation.
\end{proposition}

\begin{proof}
    The forward direction of the scalarity criterion by \cref{Lemma: Commutation scalarity necessity} remains valid over $\mathbb Z_d$, as it does not depend on the primality of $p$, and hence for a single linear equation $\widehat{E}$,
    $$
        \mu a =0
    $$
    is a necessary condition for the realisability of $\widehat{E}$ up to a scalar.
    
    Suppose now that $\mu a = 0$. If $a=0$, then $Va=0$ for every Pauli realisation of $\mu$, so the claim follows trivially no matter the realisation. Assume therefore that $a \neq 0$.
    
    By \cref{Lemma: One column reduction}, construct an invertible matrix $T \in \mathbb Z_d^{\ell \times \ell}$ such that
    $$
        T^{-1}a=\delta e_1.
    $$
    Let
    $$
        \mu':=T^{\mathsf T}\mu T.
    $$
    By \cref{lem:composite-transformed-mu}, we may write
    $$
        \mu'
        =
        \begin{pmatrix}
            0 & hb^{\mathsf T}\\
            -hb & B
        \end{pmatrix},
    $$
    where
    $$
        h=\frac{d}{\gcd(d,\delta)}.
    $$
    
    By Sarkar and Yoder's construction~\cite[Theorem~5.4]{sarkar2024_composite}, we can construct Pauli labels
    $$
        q_1, \dots, q_{\ell-1}
    $$
    realising $B$ in polynomial time. 
    
    Add one additional qudit, and let $x,z$ denote Pauli labels supported on it, chosen so that
    $$
        x^{\mathsf T}\Lambda z=1.
    $$
    If the Pauli labels $q_1, \dots, q_{\ell-1}$ are supported on $m-1$ qudits, we can choose the labels 
    $$
    x = \begin{pmatrix}
        1 \\
        0_{m-1} \\
        0 \\
        0_{m-1}
    \end{pmatrix},
    \qquad 
    z = \begin{pmatrix}
        0 \\
        0_{m-1} \\
        -1 \\
        0_{m-1}
    \end{pmatrix}
    $$
    for the additional qudit, consistently with our convention for $\Lambda$. The labels $x$ and $z$ are supported only on the additional qudit and are therefore symplectically orthogonal to all embedded labels $\iota(q_j)$.
    
    Define labels for the transformed generators by
    $$
        y_1:=hx,
    $$
    and
    $$
        y_{j+1} := b_j z + \iota(q_j),
        \qquad
        j=1,\ldots,\ell-1,
    $$
    where $\iota$ embeds the old Pauli-label space into the enlarged one.
    
    Let
    $$
        \widetilde V
        =
        \begin{pmatrix}
            y_1 & \cdots & y_\ell
        \end{pmatrix}.
    $$
    
    For $j=1, \dots, \ell-1$,
    $$
        y_1^{\mathsf T}\Lambda y_{j+1}
        =
        hb_jx^{\mathsf T}\Lambda z
        =
        hb_j.
    $$
    Moreover, for $i,j=1, \dots, \ell-1$,
    $$
    \begin{aligned}
        y_{i+1}^{\mathsf T}\Lambda y_{j+1}
        &=
        (b_iz+\iota(q_i))^{\mathsf T}
        \Lambda
        (b_jz+\iota(q_j)) \\
        &=
        \iota(q_i)^{\mathsf T}\Lambda\iota(q_j) \\
        &=
        B_{ij}.
    \end{aligned}
    $$
    Thus
    $$
        \widetilde V^{\mathsf T}\Lambda\widetilde V
        =
        \begin{pmatrix}
            0 & hb^{\mathsf T}\\
            -hb & B
        \end{pmatrix}
        =
        \mu'.
    $$
    
    Finally, transform back to the original generator basis by setting
    $$
        V:=\widetilde VT^{-1}.
    $$
    Then
    $$
    \begin{aligned}
        V^{\mathsf T}\Lambda V
        &=
        (T^{-1})^{\mathsf T}
        \widetilde V^{\mathsf T}\Lambda\widetilde V
        T^{-1} \\
        &=
        (T^{-1})^{\mathsf T}\mu'T^{-1}
        =
        \mu.
    \end{aligned}
    $$
    Choose $U_i:=D(Ve_i)$ for $i=1,\ldots,\ell$.
    By \cref{lem:pauli-normalisation}, these operators satisfy $U_i^d=I$ and realise the original commutation matrix $\mu$.
    
    It remains to check that $Va=0$. Since
    $$
        T^{-1}a=\delta e_1,
    $$
    we have
    $$
        Va
        =
        \widetilde VT^{-1}a
        =
        \delta y_1
        =
        \delta hx.
    $$
    Writing
    $$
        u=\gcd(d,\delta),
        \qquad
        \delta=u\delta',
        \qquad
        h=\frac{d}{u},
    $$
    we obtain
    $$
        \delta h=\delta'd=0
    $$
    in $\mathbb Z_d$. Therefore
    $$
        Va=0,
    $$
    and the equation associated with exponent vector $a$ has trivial Pauli label and hence evaluates to a scalar.
    
    Finally, the entire construction remains polynomial time: the matrix $T$ is obtained using the extended Euclidean algorithm, the quantities $u$ and $h$ are computed by gcd calculations, the matrix $B$ is realised using the polynomial-time Sarkar--Yoder construction, and the remaining steps consist only of polynomial-size matrix operations over $\mathbb Z_d$.
\end{proof}

\begin{lemma}[Phase adjustment for a single equation over $\mathbb Z_d$, parallels \cref{Lemma: Residual phase freedom}]
\label{Lemma: Composite phase adjustment}
    Let
    $$
        a=(a_1, \dots, a_\ell)^{\mathsf T} \in \mathbb Z_d^\ell,
    $$
    and suppose that a Pauli realisation gives
    $$
        \widehat E(U_1, \dots, U_\ell) = \omega^c I,
    $$
    while the required value is $\omega^k I$.
    
    Set
    $$
        g_a:=\gcd(d, \widetilde a_1, \dots, \widetilde a_\ell),
    $$
    where $\widetilde a_i$ are integer representatives of the entries of $a$. Then the required phase can be obtained by rephasing the generators if and only if
    $$
        g_a\mid(k-c).
    $$
    When this condition holds, a suitable rephasing can be constructed in polynomial time.
\end{lemma}

\begin{proof}
    Under the phase change
    $$
        U_i\longmapsto \omega^{s_i}U_i,
    $$
    the phase of the equation changes by
    $$
        \omega^{s^{\mathsf T}a}.
    $$
    Thus we must solve
    $$
        s^{\mathsf T}a=k-c
    $$
    over $\mathbb Z_d$. So, let
    $$
        g_a:=\gcd(d, \widetilde a_1, \dots, \widetilde a_\ell),
    $$
    where $\widetilde a_i$ are integer representatives of the entries of $a$. On the left-hand side, we claim that the possible values of
    $$
        s^{\mathsf T}a
        =
        \sum_{i=1}^{\ell}s_i a_i
    $$
    are exactly the multiples of $g_a$ modulo $d$. 
    
    To see this, in the forward direction by the definition of $g_a$, we have $g_a \mid \widetilde a_i$ for every $i$. Hence we may write $\widetilde a_i=g_a\widetilde b_i$ for some $\widetilde b_i \in \mathbb Z$. Reducing modulo $d$ gives $a_i = g_a b_i$ in $\mathbb Z_d$, and thus
    $$
        s^{\mathsf T}a
        =
        \sum_{i=1}^{\ell}s_i a_i 
        = 
        g_a \sum_{i=1}^{\ell}s_i b_i \pmod d.
    $$
    Conversely, by B\'ezout's identity, we know that there exist integers $r_0, r_1, \dots, r_\ell$ such that
    $$
        r_0d + \sum_{i=1}^{\ell} r_i \widetilde a_i = g_a.
    $$
    Reducing modulo $d$ shows that $g_a$, and hence every multiple of $g_a$, can be obtained as a value of $s^{\mathsf T}a$ by choosing each $s_i$ to be of the form $m r_i \pmod d$, for multiples of $r_i$.
    
    Therefore, as the possible values of $s^{\mathsf T}a$ are exactly the set of all multiples of $g_a$ modulo $d$, the congruence
    $$
        s^{\mathsf T}a = k-c
    $$
    over $\mathbb Z_d$ is solvable if and only if $k-c$ is also a multiple of $g_a$, i.e. if and only if
    $$
        g_a \mid (k-c).
    $$
    When this condition holds, the required coefficients can be obtained from the B\'ezout coefficients computed using the extended Euclidean algorithm, giving an explicit choice of $s$ in polynomial time.
\end{proof}

\begin{corollary}[Constructive decision for a single equation]
\label{Corollary: Composite single equation decision}
    Let $d\geq2$, let $a\in\mathbb Z_d^\ell$, and let $k\in\mathbb Z_d$. Suppose that the prescribed alternating matrix $\mu$ is compatible with the local commutativity requirements of $a^{\mathsf T}x=k$. Set
    $$
        g_a:=\gcd(d,\widetilde a_1,\ldots,\widetilde a_\ell).
    $$
    Here $\widetilde a_i$ are integer representatives of the entries of $a$. The equation admits an operator solution realising $\mu$ if and only if
    $$
        \mu a=0\qquad\text{and}\qquad g_a\mid k.
    $$
    These conditions can be checked in polynomial time, and whenever they hold, a satisfying Pauli assignment, represented by labels and phases, can be constructed in polynomial time.
\end{corollary}

\begin{proof}
    Any operator solution must satisfy $\mu a=0$ by \cref{Lemma: Commutation scalarity necessity}. For any assignment satisfying local commutativity and $U_i^d=I$, we also have
    $$
        \widehat E(U_1,\ldots,U_\ell)^{d/g_a}
        =\prod_{i=1}^{\ell}U_i^{\widetilde a_i d/g_a}
        =I.
    $$
    Thus, if the equation value is $\omega^kI$, then $\omega^{kd/g_a}=1$, equivalently $g_a\mid k$.

    Conversely, suppose both conditions hold. By \cref{Proposition: Composite single equation realisation} and \cref{cor:scalar-equation-phases}, we can construct normalised Pauli operators realising $\mu$ with equation value $\omega^cI$. Applying the same power identity gives $g_a\mid c$, and hence $g_a\mid(k-c)$. By \cref{Lemma: Composite phase adjustment}, the operators can therefore be rephased to satisfy the equation. The construction, evaluation of the scalar phase, and rephasing all take polynomial time using labels and integer phase exponents. When $a=0$, we have $g_a=d$ and the criterion reduces to $k=0$ modulo $d$.
\end{proof}

The condition $g_a\mid k$ is also exactly the criterion for classical satisfiability of the single equation. Consequently, a single equation cannot admit an operator solution without admitting a classical solution, although prescribing $\mu$ imposes the additional requirement $\mu a=0$.

\end{document}